\documentclass[aps,prx,twocolumn,superscriptaddress]{revtex4}
\usepackage{tabularx}
\usepackage{graphicx}
\usepackage{dcolumn}
\usepackage{amsfonts,amsmath,amssymb,bm,mathrsfs}
\usepackage{xcolor}

\usepackage[utf8]{inputenc}
\usepackage[colorlinks=true,allcolors=blue]{hyperref}
\usepackage{multirow}
\usepackage{textcomp}

\begin{document}
\title{Raman-Active Modes and Doping Effects in Boron Nitride Nanotubes
}
\date{\today}

\author{M.~Ataei}
\affiliation{Department of Physics, Faculty of Science, Ferdowsi University of Mashhad, Mashhad, Iran
}

\author{I. Abdolhosseini~Sarsari}  \email{abdolhosseini@iut.ac.ir}
\affiliation{Department of Physics, Isfahan University of Technology, Isfahan, 84156-83111, Iran}


\begin{abstract}
We have carried out density functional theory (DFT) and density functional tight-binding (DFTB) calculations to study the Raman-active modes of boron nitride nanotubes (BNNTs). We also predict the interatomic forces using machine-learning interatomic potentials (MLIPs) to determine the force constants and obtain the vibrational modes. We benchmark DFTB and MLIP calculations against DFT for high-symmetry armchair $(n,n)$ and zigzag $(n,0)$ nanotubes to examine the accuracy, flexibility, and constraints of these computationally efficient approaches. We leverage the scalability of the MLIPs to investigate large-diameter chiral $(n,n/2)$ and $(n,n/4)$ BNNTs which are problematic to study with standard $\textit{ab initio}$ approaches. The evolution of the main optical Raman-active mode with the tube diameter is characterized by a general upshift converging to the $1363\text{--}1368~\mathrm{cm^{-1}}$ region (in agreement with experimental planar $h$-BN values), the differences between zigzag, armchair, and chiral configurations being very small ($<5~\mathrm{cm^{-1}}$) for larger diameters. Finally, the $\Gamma$-point RGDOS within the mass-approximation approach is used to investigate the effects of site-specific carbon doping ($\mathrm{C_B}$ and $\mathrm{C_N}$) and isotopic substitution ($^{10}\mathrm{B}$ and $^{15}\mathrm{N}$), showing the presence of distinct sublattice-dependent shifts and a universal one-mode alloy behavior. The present work proposes a practical computational scheme for a reliable large-scale prediction of Raman-active modes of BN-based nanostructures.

\end{abstract}


\maketitle

\section{Introduction}
\label{sec:intro}

Single-walled boron nitride nanotubes (SWBNNTs) were first synthesized in 1995 \cite{Chopra1995} and can be thought of as rolled up sheets of hexagonal boron nitride ($h$-BN). They have a wide bandgap of about 5 eV, which is weakly dependent on chirality in the pristine structures \cite{blase1994stability,serhan2020electronic}, high oxidation resistance up to $900~^\circ\mathrm{C}$ \cite{chen2004boron}, an elastic modulus of about $1.2~\mathrm{TPa}$ \cite{chopra1998measurement} and excellent thermal conductivity \cite{chang2006isotope}. 

The electromechanical response of BNNTs is strongly diameter-dependent. The piezoelectric constants of smaller nanotubes are larger and can be enhanced for certain vacancy configurations \cite{kundalwal2021enhancing}. Apart from the size-dependent effects, chemical doping provides an efficient means to tailor the electronic bandgap.
The DFT calculations reveal that doping of elements such as Al, S, C, O, and Si can induce significant changes in the surface chemical activity and adsorption properties \cite{yadav2023insights}. Results demonstrate the importance of doping-induced changes in the electronic structure and surface reactivity in the design of BNNTs for advanced catalytic and sensing applications.

Raman spectroscopy gives valuable information about the vibrational modes of boron nitride nanotubes (BNNTs) which is useful in determining their structural stability, bonding states, and optical properties. The Raman intensity and optical contrast of hexagonal BN ($h$-BN) have been shown to be reliable indicators of the number of layers, as the intensity of the Raman mode $E_{2g}$  increases with the number of layers ~\cite{gorbachev2010hunting}. Moreover, Saha et al. reported that the Raman mode $E_{2g}$ of crystalline $h$-BN shifts to higher wavenumbers under pressure, consistent with hexagonal to wurtzite transition near $13~\mathrm{GPa}$. The multi-walled BN nanotubes show irreversible structural change at about $12~\mathrm{GPa}$ while the change in $h$-BN is reversible ~\cite{saha2006comparative}.
Seo et al. showed that $h$-BN has a large redshift of the $E_{2g}$ peak at high temperature due to lattice expansion, whereas BNNTs are structurally stable with no observable peak shift, indicating their resistance to thermal stress ~\cite{seo2025fundamental}. In case of doping with silicon, BNNTs exhibit a shift of the $E_{2g}$ Raman mode from $1376~\mathrm{cm^{-1}}$ to $1371~\mathrm{cm^{-1}}$. This $5~\mathrm{cm^{-1}}$ red-shift is due to the larger size of Si dopants that causes bond elongation and a softening effect, and also the substitution of Si atoms reduces the density of nitrogen-rich defect sites, leading to a narrower FWHM (from $38~\mathrm{cm^{-1}}$ to $30~\mathrm{cm^{-1}}$) than pristine BNNTs~\cite{cho2009electronic}.

Tersoff-based potentials and their extensions, as well as ReaxFF force fields, have been widely used to model the structural and thermal properties of pristine and modified BNNTs ~\cite{choyal2020effect,mercan2022comparative,albooyeh2020effect,bedi2022molecular,los2017extended,sharma2023thermoatomic,kinaci2012thermal,dethan2022thermal,hisama2024molecular}. These classical potentials are highly computationally efficient, however, the limitation in their parameterization may endanger the accuracy of the vibrational predictions, in particular of the Raman-active phonon modes. Furthermore, direct calculation of the Raman-active phonon modes in classical molecular dynamics packages such as LAMMPS is not trivial, as the Raman intensities depend not only on atomic displacements and interatomic forces but also on the variation of the polarizability tensor, which is not explicitly considered in standard classical force fields. To overcome these limitations, first, we use a machine-learning interatomic potential, the Gaussian Approximation Potential for $h$-BN (GAP-hBN)~\cite{thiemann2020machine}.
This potential was originally developed for hexagonal boron nitride and its predictive capacity was later studied for related nanostructures. GAP-hBN is employed in LAMMPS to obtain relaxed atomic configurations and interatomic forces, which are subsequently interfaced with the Phonopy framework~\cite{Togo2015} for phonon calculations. We follow the evolution of the Raman-active phonon modes over a broad range of tube diameters and chiralities by comparing the calculated atomic displacement patterns with those obtained from first-principles density functional theory (DFT) and density functional tight-binding (DFTB) references. Moreover, we explore the effect of substitutional carbon doping on these vibrational signatures by applying the mass-approximation scheme within the Raman intensity-weighted $\Gamma$-point density of states (RGDOS) approach \cite{hashemi2019efficient}. The combined computational strategy provides a computationally efficient and effective framework for the simulation of Raman spectra in extended BNNT nanostructures, where full ab initio calculations are computationally prohibitive.

\section{Computational Details}
\label{sec:methodology}

All the first-principles calculations have been performed within plane wave calculation DFT using the PBEsol~\cite{perdew2008} functional for the exchange-correlation term. The electronic wave functions were expanded in a plane wave basis with a cutoff energy of $500~\mathrm{eV}$. The geometry optimization was performed until the total energy difference and ionic forces were converged to below $10^{-7}$~eV and $1~\mathrm{meV/\AA}$, respectively. The Brillouin zone of the primitive cell was sampled with $1\times 1\times 8$ mesh for armchair and $1\times 1\times 9$ mesh for zigzag. The polarizability tensors for the Raman calculations were computed by the finite-displacement method.

To efficiently model large-scale BNNT systems with reasonable accuracy, we used the self-consistent charge density functional tight-binding (SCC-DFTB) method~\cite{elstner1998self}, an approximate method derived from density functional theory. The methodology has been successfully applied to various nanostructures such as BNNTs ~\cite{zhang2023achieving,monavari2024dftb,sandonas2019doping}, 2D materials ~\cite{niehaus2019towards,sakhraoui2023effect} and biomolecular systems~\cite{elstner2000self}. The Hamiltonian, overlap, and repulsive parameters were taken from the public DFTB repository~\cite{frenzel2004semi,hourahine2025recent}. Structural optimizations were performed until the residual atomic forces were less than $10^{-4}~\mathrm{eV/\AA}$. The Brillouin-zone sampling for the vibrational and Raman calculations was done in the same way as for the DFT calculations. The first approach involves the calculation of the Raman intensities for single phonon modes within the DFTB framework by means of the finite-displacement method. In the second approach the structural optimization and force calculations were still done with DFTB, but Phonopy was used to extract the irreducible representations and analyze the phonon eigenvectors for the identification of the Raman-active modes.

The interatomic interactions were described by GAP-hBN in these calculations. The BNNT structures were relaxed at zero external pressure using the \texttt{box/relax} fix in LAMMPS, followed by an energy minimization to a convergence of the atomic forces below $10^{-10}~\mathrm{eV/\AA}$. LAMMPS force calculations were performed using GAP-hBN and the obtained force sets were processed in \texttt{Phonopy} to obtain irreducible representations and analyze phonon eigenvectors, following the same procedure as the second DFTB-based approach for the identification of Raman-active modes.

The Raman response of doped BNNTs has been calculated using the method given in Refs.~\cite{hashemi2019efficient,kou2020simulating}. In the harmonic approximation the lattice dynamics is described by 

\begin{equation}
M_{k} \omega^{2} \mathbf{v}(k0)
= \sum_{k',l} \Phi(k'l, k0) 
  \exp(-i \mathbf{q} \cdot \mathbf{R}_{l}) 
  \mathbf{v}(k'0),
\label{eq:1}
\end{equation}
where $\mathbf{v}(kl)$ is the eigenvector corresponding to the displacement of atom $k$ in cell $l$ with atomic mass $M_k$ at wave vector $\mathbf{q}$ and $\Phi$ is the force-constant matrix.

In this framework, the mass-defect approximation is employed, where only the atomic masses are substituted in Eq.~\eqref{eq:1} while retaining the harmonic force constants of the pristine system. This enables the transfer of the primitive-cell force constants into an expanded supercell with a configurational mass distribution, thereby explicitly isolating the vibrational response arising from mass disorder. Consequently, the resulting spectra delineate the fundamental mass-defect signatures for $\mathrm{C_B}$ and $\mathrm{C_N}$ substitutions across the investigated doping regime.


The $\Gamma$-point of the supercell folds some phonon modes of the primitive cell. To identify the correspondence of the supercell eigenmodes with the pristine Raman-active modes of the primitive cell, we project the supercell eigenmodes onto the primitive cell eigenmodes. The resulting overlap is

\begin{equation}
w_{ij}= \langle \mathbf{v}^{PUC,i} | \mathbf{v}^{SC,j} \rangle
= \sum_{\alpha,k,l} v^{PUC,i}_{\alpha}(k0)\,
  v^{SC,j}_{\alpha}(kl),
\label{eq:2}
\end{equation}
 where $w_{ij}$ is the projection weight that gives the contribution of primitive-cell Raman-active mode $i$ to supercell mode $j$. Then, the supercell Raman tensor is given by
 \begin{equation}
R^{SC,j}= \sum_{i} w_{ij} R^{PUC,i},
\label{eq:3}
\end{equation}
where the summation is over Raman-active primitive modes. Then the Raman intensity is 
 
\begin{equation}
I^{SC,j}\! \approx\!
\left| 
  \mathbf{e}_s \!\cdot\! \mathbf{R}^{SC,j} \!\cdot\! \mathbf{e}_i 
\right|^2,
\label{eq:4}
\end{equation} 
 where $\mathbf{e}_i$ and $\mathbf{e}_s$ are the polarization vectors of incoming and scattered light. This approach allows us to skip explicit polarizability computations on all defect configurations and vibrational modes, which considerably decreases the computational cost.

\section{Results}
\begin{figure}
    \centering
 \includegraphics[width=0.95\linewidth]{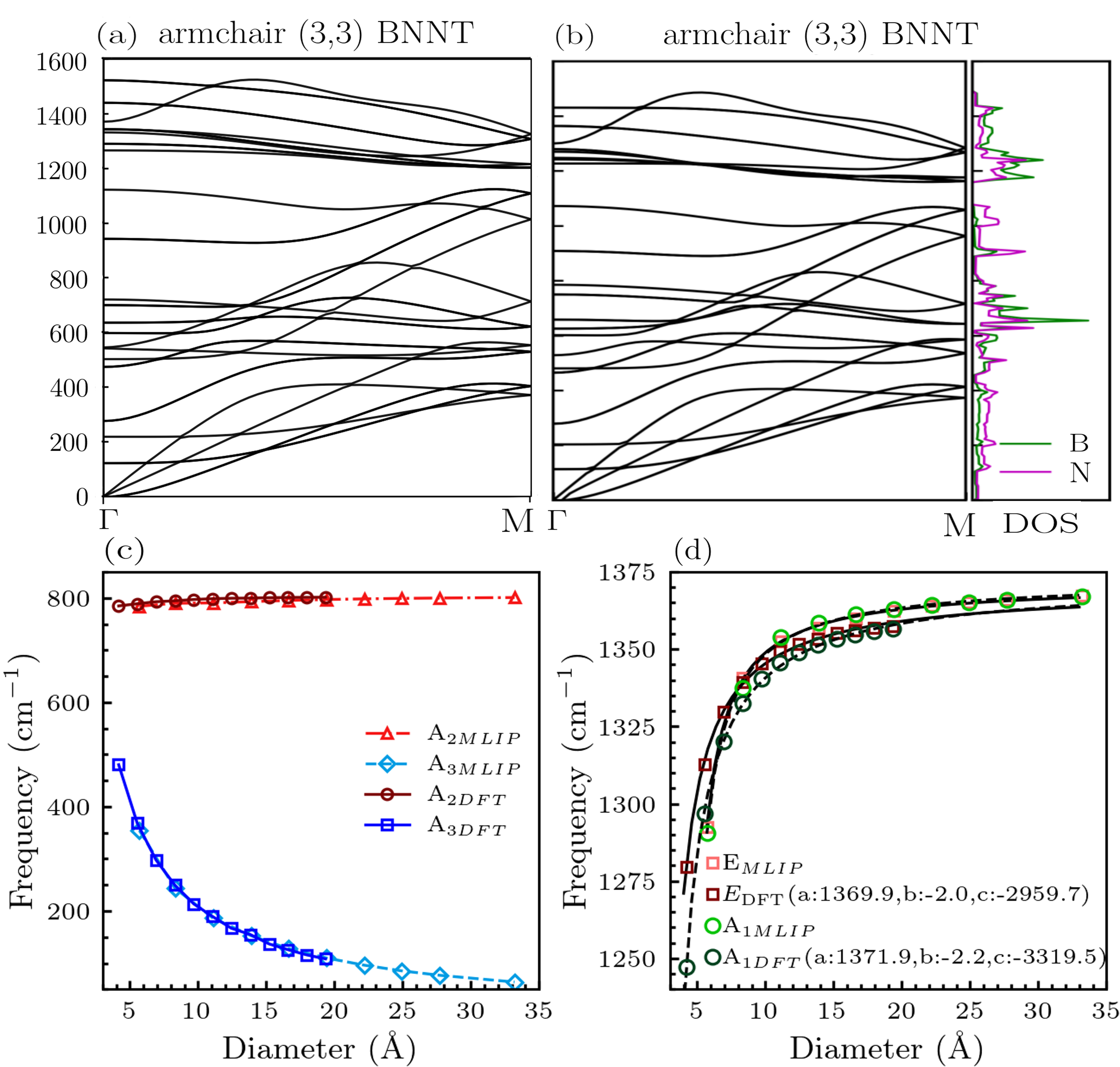}
    \caption{Phonon dispersion relations along the high-symmetry channel from $\Gamma$ to $\mathrm{M}$ and the related phonon DOS for armchair BNNTs: (a) DFTB and (b) DFT computations for the (3,3) tube, together with the DFT partial DOS. (c) Frequencies of low- and (d) high-frequency Raman-active modes vs. nanotube diameter. Comparison of DFT benchmarks with the GAP-hBN machine-learning potential.}
   
    \label{fig:ramana}
\end{figure} 
\begin{figure}
    \centering
 \includegraphics[width=0.95\linewidth]{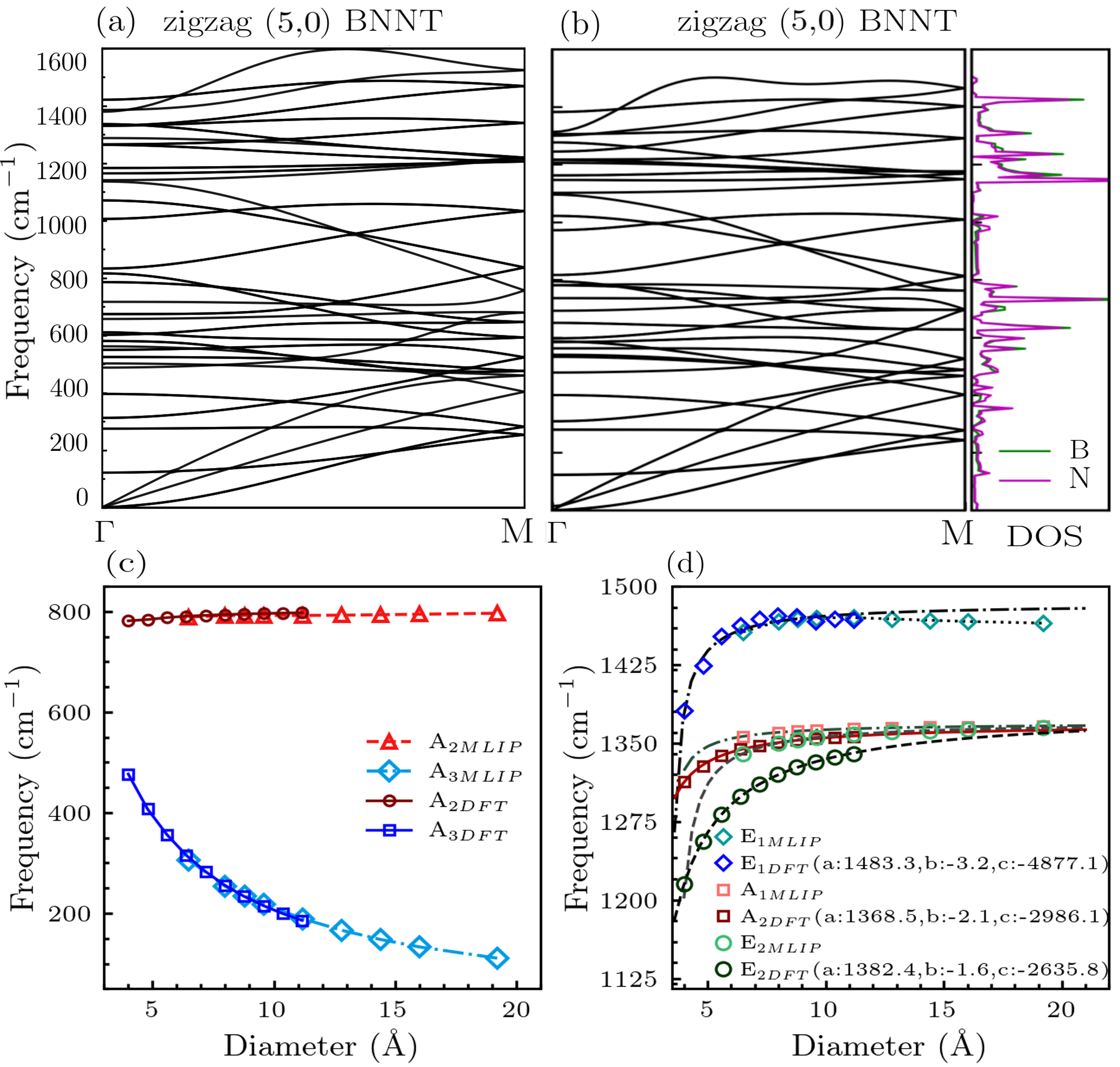}
    \caption{Phonon dispersion relations along the high-symmetry path $\Gamma$-$\mathrm{M}$ and the related phonon DOS for zigzag BNNTs: (a) DFTB and (b) DFT computations for the (5,0) tube with the DFT derived partial DOS. (c) Low- and (d) high-frequency Raman-active mode frequencies as a function of the nanotube diameter benchmarked using DFT against the GAP-hBN machine-learning potential.}
    
    \label{fig:ramanz}
\end{figure} 

Hexagonal boron nitride ($h$-BN) exhibits a characteristic Raman-active $E_{2g}$ phonon mode, which in boron nitride nanotubes is transformed into the tangential mode (TM) $A_{1}$. This mode has been observed experimentally in the range $1356\text{--}1370~\mathrm{cm^{-1}}$ \cite{He2023,LIM2007346,Zhi2005,amin2020boron,Amin2019}. To quantify the variation of the Raman-active mode frequency with nanotube diameter, the data were fitted using the following formula:

\begin{equation}
    \omega(D) = \frac{c + aD}{\,b + D\,},
    \label{eq:diameter-fit}
\end{equation}

where $\omega$ and $D$ are the frequency of mode and diameter of nanotube, respectively. The fitting coefficients 
$a$, $b$, and $c$ are obtained by nonlinear least-squares regression. This functional form appropriately depicts the convergence of the Raman frequency to the $h$-BN sheet limit with increasing diameter. The fitting parameters derived for the DFT-based results are displayed in the labels of Fig.~\ref{fig:ramana}(d) and Fig.~\ref{fig:ramanz}(d) to directly compare theoretical predictions with experimental results.

The phonon dispersion curves calculated by DFTB are shown in Figures~\ref{fig:ramana}(a) and \ref{fig:ramanz}(a), while Figures~\ref{fig:ramana}(b) and \ref{fig:ramanz}(b) show the phonon dispersion and partial phonon density of states (PDOS) obtained from DFT for armchair (3,3) and zigzag (5,0) BNNTs, respectively. This comparison indicates that the overall branch topology is recreated precisely by DFTB with no imaginary frequencies in the Brillouin zone, providing evidence for dynamically stable structures. The PDOS spectra obtained from DFT demonstrate dependence of the spectral response on the atomic composition. The results show that for the armchair structure, nitrogen yields a slightly higher contribution in the low-frequency region, whereas the lighter boron atoms dominate the phonon density of states at high frequencies. In contrast, the contribution of both species in the zigzag structure is more uniform and this difference is less marked. The zigzag tube also reveals a set of sharper and more localized peaks coming from combined B--N vibrations. Such frequency-dependent trends show a significant dynamical anisotropy of the two lattice geometries, highlighting the considerable dependence of the phonon behavior, notably the optical modes, on the orientation of the BN lattice. The phonon dispersion curves extend up to about $1500~\mathrm{cm^{-1}}$ and contain a number of optical branches associated with stretching and bending modes. However, DFTB exhibits a consistent blue shift of these optical frequencies. These deviations are similar to earlier observations for $h$-BN by Niehaus et al.~\cite{niehaus2019towards}, where the matsci-0-3 parameterization causes an upward shift of roughly $150~\mathrm{cm^{-1}}$ near the $\Gamma$ point. A similar behavior is observed for the BNNTs explored here, where DFTB predicts higher optical frequencies, but maintains the overall dispersion topology and relative branch ordering. Therefore, DFTB can be a reasonably accurate and cost-effective framework to capture the vibrational dynamics in extended nanostructures, if a rigid redshift is applied to the DFTB optical branches to achieve a match with DFT benchmarks.

Besides the analysis of the dispersion, we now focus on the effect of the diameter on the main Raman-active modes. Figs.~\ref{fig:ramana}(c) and \ref{fig:ramanz}(c) demonstrate the effect of diameter on the $A_2$ and $A_3$ (radial breathing mode) phonon branches for armchair and zigzag BNNTs, respectively. Although they differ in chirality, the two systems exhibit the same behavior. The two branches have different behaviors: the $A_2$ mode shows a small blue shift with increasing diameter, whereas the $A_3$ mode shows a strong red shift to lower frequencies. The MLIP-based results are compared to DFT simulations, with excellent agreement, establishing the reliability of this approach to capture the diameter-dependent behavior of these phonon branches in large-scale systems.

The diameter dependence of the high-frequency optical modes, $A_{1}$ (tangential mode) and $E$ (axial shear mode), is further investigated in Fig.~\ref{fig:ramana}(d). Both modes exhibit a rapid frequency increase at small diameters, followed by saturation toward larger diameters. Notably, DFT calculations predict a distinct frequency splitting between these modes at small diameters ($d \lesssim 9~\mathrm{\AA}$), which progressively diminishes as the modes converge toward the flat-sheet limit. While the MLIP results accurately reproduce the overall asymptotic behavior and saturation values, they underestimate this curvature-induced splitting in the high-curvature regime. Based on these DFT findings, the close frequency proximity of these modes in larger-diameter nanotubes suggests that they could potentially overlap, which may theoretically contribute to a slight asymmetry in the measured Raman line shape.

\begin{figure}
    \centering
 \includegraphics[width=0.95\linewidth]{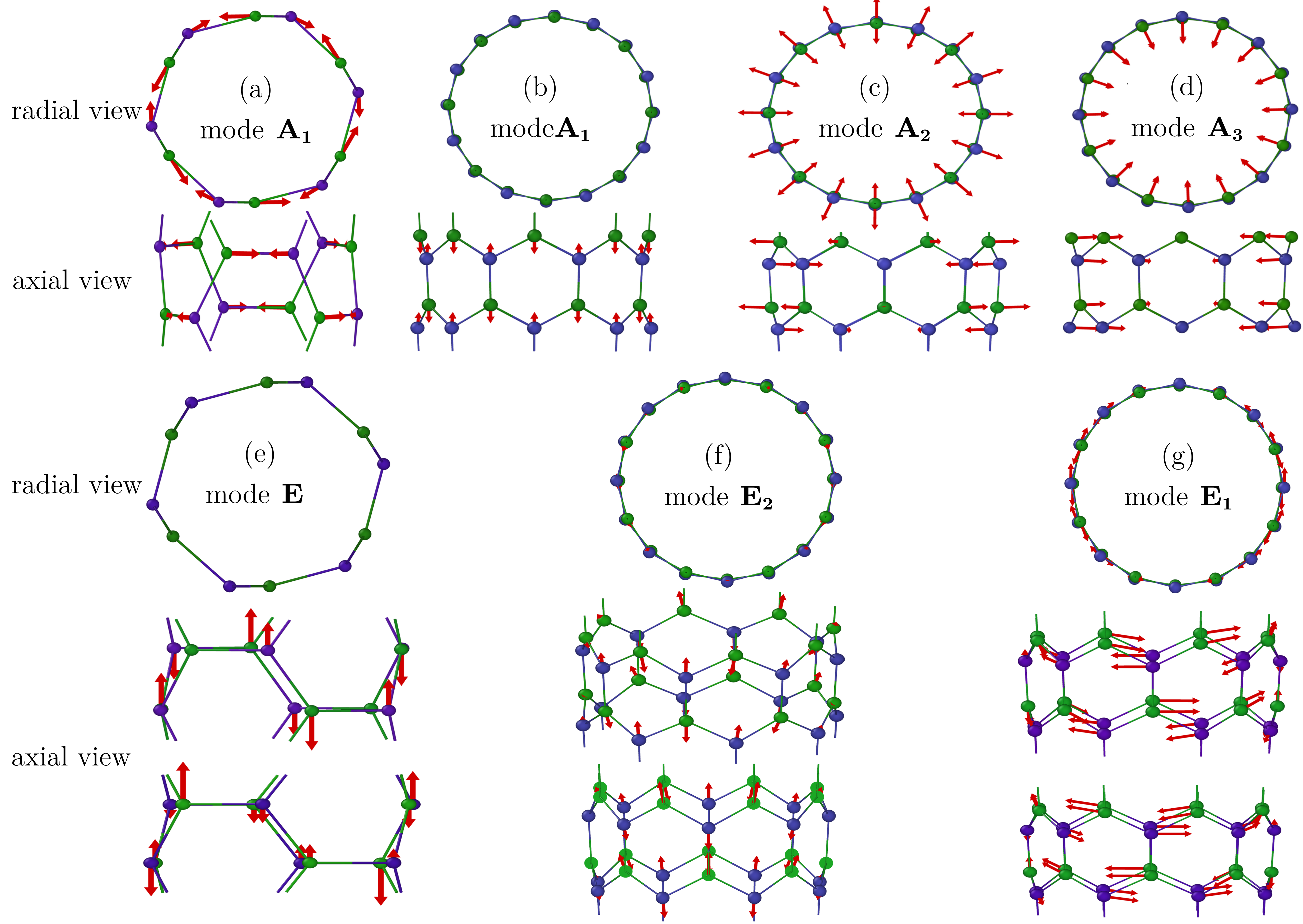}
    \caption{Atomic displacement representations of the Raman-active modes of BNNTs. The blue and green spheres represent the B and N atoms respectively, and the arrows represent the displacement vectors. Figures (a) and (e) correspond to armchair BNNTs, Figures (b), (f) and (g) relate to zigzag BNNTs while Figures (c) and (d) illustrate Raman-active modes common to both configurations, depicted here for a zigzag BNNT.}
    \label{fig:vibmodes}
\end{figure}

The diameter-dependent trends of the $A_1$ (axial mode), $E_1$ (tangential mode) and $E_2$ (circumferential shear mode) are presented in Fig.~\ref{fig:ramanz}(d). The frequency of all three modes increases with the tube diameter. The MLIP predictions for the $A_1$ mode agree very well with the DFT benchmarks for almost all diameters without any shift, while the unshifted MLIP-predicted $E_1$ frequencies are systematically underestimated compared to DFT. Therefore, the MLIP $E_1$ data are shifted up by $90~\mathrm{cm^{-1}}$ in Fig.~\ref{fig:ramanz}(d) for easier visual comparison. The MLIP model reproduces the steep initial increase with diameter and its asymptotic convergence with the $A_1$ mode toward the flat-sheet limit at larger diameters for the lowest-frequency optical branch ($E_2$), though it moderately overestimates the DFT frequencies in the small-diameter regime. While the MLIP developed by Thiemann \textit{et al.}~\cite{thiemann2020machine} was demonstrated to describe pristine and moderately curved structures accurately, such machine-learning potentials typically have reduced quantitative accuracy for small-diameter nanotubes due to strong curvature effects and rehybridization. The agreement is however considerably improved for larger diameters. Overall the MLIP technique is able to reproduce the basic DFT phonon trends in zigzag BNNTs, showing its reliability to describe vibrational properties in large-scale systems effectively. We expand this strategy to study chiral nanotubes using these consistent results for the zigzag and armchair configurations.

The atomic displacement patterns of the Raman-active phonon modes of boron nitride nanotubes (BNNTs) in armchair and zigzag configurations are shown in Fig.~\ref{fig:vibmodes}. Boron atoms are shown as blue spheres, and nitrogen atoms as green spheres. The $A_1$ (tangential) mode is presented in Fig.~\ref{fig:vibmodes}(a), in which the atoms move along the chemical bonds in a plane orthogonal to the tube axis. In contrast, the $A_1$ (axial) mode for the zigzag structure depicted in Fig.~\ref{fig:vibmodes}(b) corresponds to displacements along the tube axis with nearby atoms moving in opposite directions. The $A_2$ and $A_3$ modes [Figs.~\ref{fig:vibmodes}(c,d)] are shown exclusively for the zigzag case, since both chiralities have the same displacement pattern. In the $A_2$ mode, the atoms are displaced radially toward the center of the tube. The $A_3$ mode corresponds to the radial breathing mode (RBM), which is defined by the in-phase radial displacement of all atoms.

\begin{figure}
    \centering
 \includegraphics[width=0.95\linewidth]{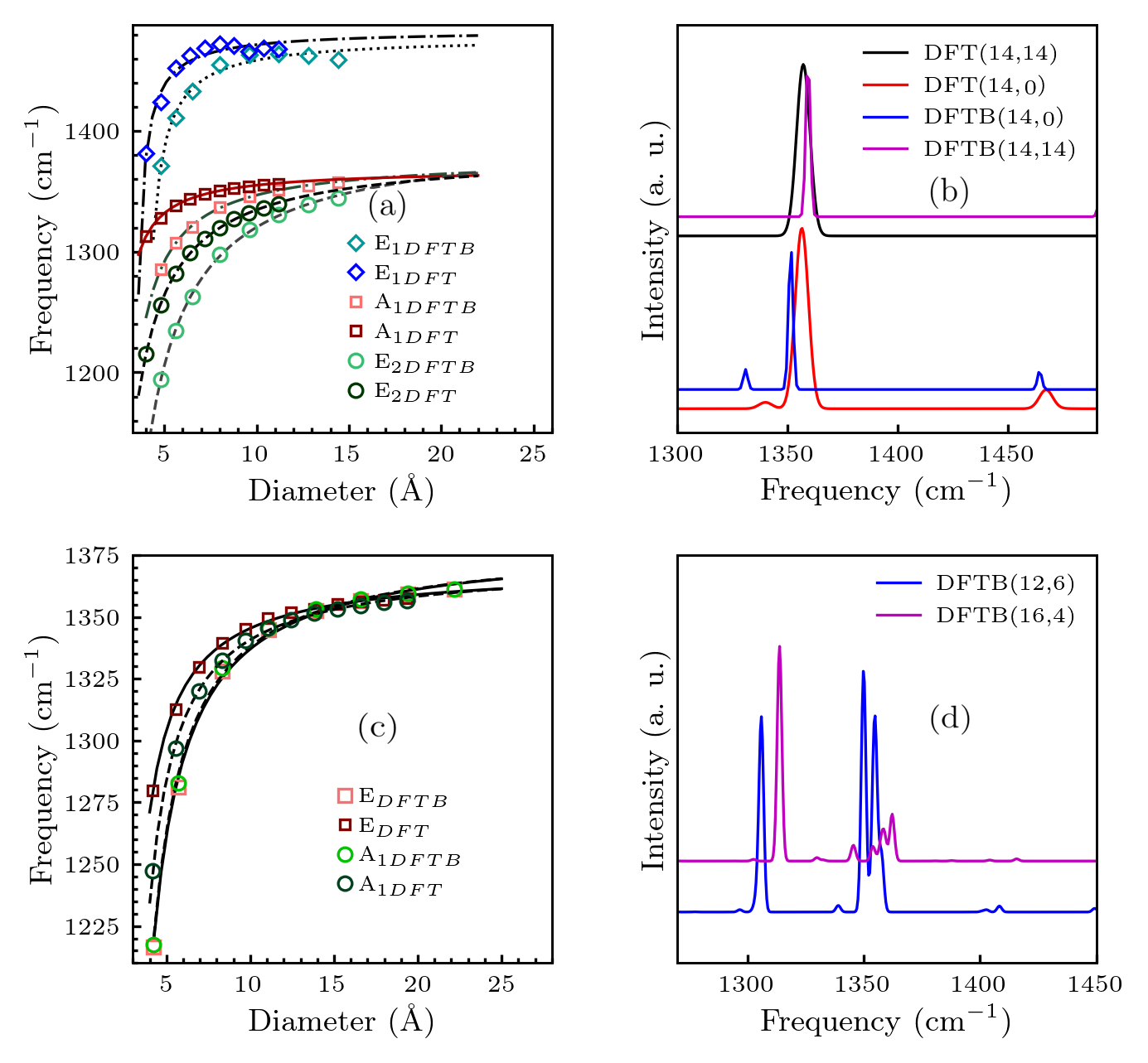}
    \caption{(a) and (c) Raman-active modes of high frequencies vs nanotube diameter for zigzag and armchair BNNTs, respectively. (b) Raman spectra normalized for (14,14) and (14,0) BNNTs. (d) Raman spectra of (12,6) and (16,4) BNNTs. In all Figures, DFT is used as reference and the DFTB frequencies (and related spectra) are uniformly pushed down by $125~\mathrm{cm^{-1}}$ for comparison and alignment.
}
   \label{fig:dftbc}
\end{figure} 

In the Raman spectrum of BNNTs, there are also several doubly degenerate modes. The armchair mode $E$ [Fig.~\ref{fig:vibmodes}(e)] and the zigzag mode $E_2$ [Fig.~\ref{fig:vibmodes}(f)] involve atomic displacements along the tube axis. In contrast, the $E_1$ zigzag mode [Fig.~\ref{fig:vibmodes}(g)] consists of tangential displacements, i.e., the atoms move along directions that lie in a plane perpendicular to the tube axis. This motion is neither completely radial nor purely axial, but rather directed tangentially on the curved surface of the nanotube. The amplitude of these tangential displacements varies along the circumference as seen in Fig.~\ref{fig:vibmodes}(g): it is larger on two sides of the tube and much smaller on the other two sides. Identifying such unambiguous distinctions among radial, axial, and tangential vibrations of atoms in Raman-active modes is essential for the interpretation of phonon spectra and for analyzing the evolution of these modes as a function of tube diameter or other structural parameters using the MLIP framework.

The dependence of high-frequency Raman-active modes on BNNT diameter and chirality is summarized in Fig.~\ref{fig:dftbc}, comparing the DFTB results against the DFT reference. The BN nanotube structures were initially relaxed using DFTB, analogous to the MLIP approach discussed previously. Small atomic displacements were generated using \textsc{Phonopy}, and the corresponding forces were calculated using DFTB. The irreducible representations at the $\Gamma$ point were obtained from these forces. The resulting vibrational patterns were visualized using a Python script combined with \textsc{Ovito}~\cite{stukowski2010visualization}. The patterns were then compared with the corresponding DFT displacement patterns to identify and assign the Raman-active modes.

Figures~\ref{fig:dftbc}(a) and (c) present the high-frequency Raman-active modes as a function of the nanotube diameter for zigzag and armchair BNNTs, respectively.  Both DFT and DFTB predict a steep increase in the mode frequencies for small diameters, approaching the flat-sheet limit asymptotically. The agreement between the two approaches is much closer at larger diameters. For the zigzag case, we observe a pronounced frequency splitting between the $E_1$ and $A_1$ modes for small diameters, which narrows as the tube diameter increases. As found in previous benchmarks by Niehaus \textit{et al}.~\cite{niehaus2019towards}, the standard DFTB parameterizations systematically overestimate the high-frequency optical phonon modes in $h$-BN. Therefore, the DFTB frequencies in Figs.~\ref{fig:dftbc}(a) and (c) were shifted down uniformly by 125~cm$^{-1}$ to allow a direct comparison of the diameter-scaling trends with DFT.

\begin{figure}
    \centering
 \includegraphics[width=0.95\linewidth]{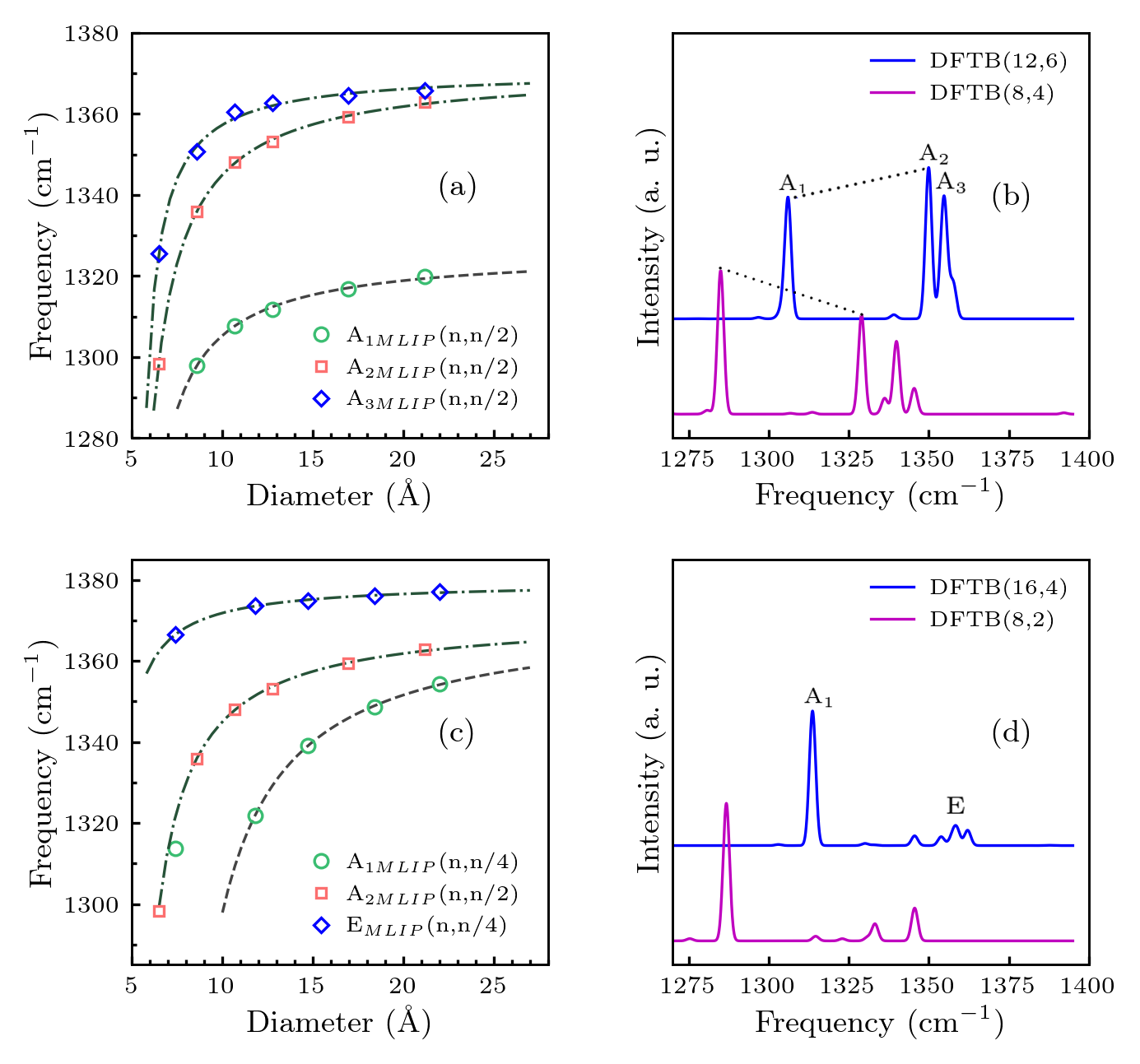}
    \caption{(a,c) Frequencies of the major Raman-active modes in the 1270\text{--}1400~{cm$^{-1}$} area as a function of nanotube diameter for chiral BNNTs $(n,n/2)$ and $(n,n/4)$, respectively. The results were obtained by the MLIP approach. (b,d) DFTB Raman spectra of the $(12,6)$ and $(8,4)$ BNNTs and of the $(16,4)$ and $(8,2)$ BNNTs, respectively, demonstrating the evolution of the Raman modes with the nanotube diameter.
    }
    \label{fig:dftbchai}
\end{figure} 

In Figs.~\ref{fig:dftbc}(b) and (d), the Hessian matrix was directly obtained from DFTB calculations and the Raman-active modes were explicitly evaluated and plotted. This approach is more computationally demanding than the displacement-based workflow, but still far cheaper than full DFT. The good agreement of atomic displacement patterns produced from DFT and DFTB shows that DFTB gives a reliable representation of the relevant Raman-active vibrations. This direct implementation also reveals additional Raman-active modes, some of them outside the frequency range $1300\text{--}1500~\mathrm{cm^{-1}}$. Nevertheless, within the frequency window of interest the agreement with DFT is still good. The DFTB spectra in Figures~(b) and~(d) were shifted uniformly downward by $125~\mathrm{cm^{-1}}$ to provide a direct visual comparison with the DFT reference. The affordable computational cost of DFTB enables us to easily extend the calculations to less symmetric chiral nanotubes, such as $(n, n/2)$ and $(n, n/4)$, where the reduced symmetry in the structure leads to a higher number of Raman-active modes.

The evolution of high-frequency Raman-active modes ($1270\text{--}1400~\mathrm{cm^{-1}}$) as a function of the BNNT diameter is depicted in Figures~\ref{fig:dftbchai}(a) and~(c). To efficiently assess a wide range of diameters we employed a combined approach comparable to the above mentioned method. For small diameter tubes, we identified in the DFTB approach the Raman-active modes and the relevant atomic displacement patterns. For larger systems, when direct DFTB calculations are computationally too expensive, the MLIP framework was used to follow the respective vibrational branches. The technique is based on the fact that the patterns of the mode displacements are conserved upon increasing the diameter, albeit their frequencies change slightly. We find that the computationally efficient MLIP method can reliably trace the diameter-dependent evolution of Raman-active modes across a wide range of tube sizes by matching the atomic displacement patterns between the DFTB and MLIP approaches, thereby capturing the structural scaling trends established by our benchmark calculations.

Figures~\ref{fig:dftbchai}(a) and~(b) highlight the behavior of the most prominent Raman-active modes in the $1270\text{--}1400~\mathrm{cm^{-1}}$ range for chiral $(n,n/2)$ BNNTs, derived with the combined DFTB-MLIP technique described above. In Figure~(a), the frequencies of the two highest modes increase with the tube diameter and slowly approach $\sim1367~\mathrm{cm}^{-1}$. A further mode, denoted as $A_1$, starts near $\sim1300~\mathrm{cm}^{-1}$ for small diameters, shifts toward $\sim1320~\mathrm{cm}^{-1}$, and displays a weaker diameter dependence. Figure~(b) compares the Raman spectra of $(8,4)$ and $(12,6)$ nanotubes and shows that the intensity of this $A_1$ feature is significantly reduced with increasing diameter and is negligible for larger-diameter nanotubes.

Figure~\ref{fig:dftbchai}(c) presents results for BNNTs with chiral indices $(n,n/4)$. We identify two dominant Raman-active modes, using the same approach of mode assignment as in the previous paragraph. For comparison, we also plot the mode $A_2$ identified as the dominant Raman-active mode for the family $(n, n/2)$. All three modes increase in frequency with increasing diameter, with the $E$ and $A_{1}$ modes tending toward $\sim1378~\mathrm{cm}^{-1}$ and $\sim1363~\mathrm{cm}^{-1}$, respectively. This small mode separation may be exaggerated by significant curvature at small diameters or the inherent level of theory, and it is likely to emerge as an asymmetric peak broadening rather than a distinct feature in realistic spectra.

The spectra of the $(8,2)$ and $(16,4)$ nanotubes are also compared in Figure \ref{fig:dftbchai}(d). In both cases, the major peak corresponds to the $A_1$ vibration, which suggests that this mode is the main Raman-active vibration in the chiral $(n,n/4)$ BNNT family.

\begin{figure}
    \centering
 \includegraphics[width=0.95\linewidth]{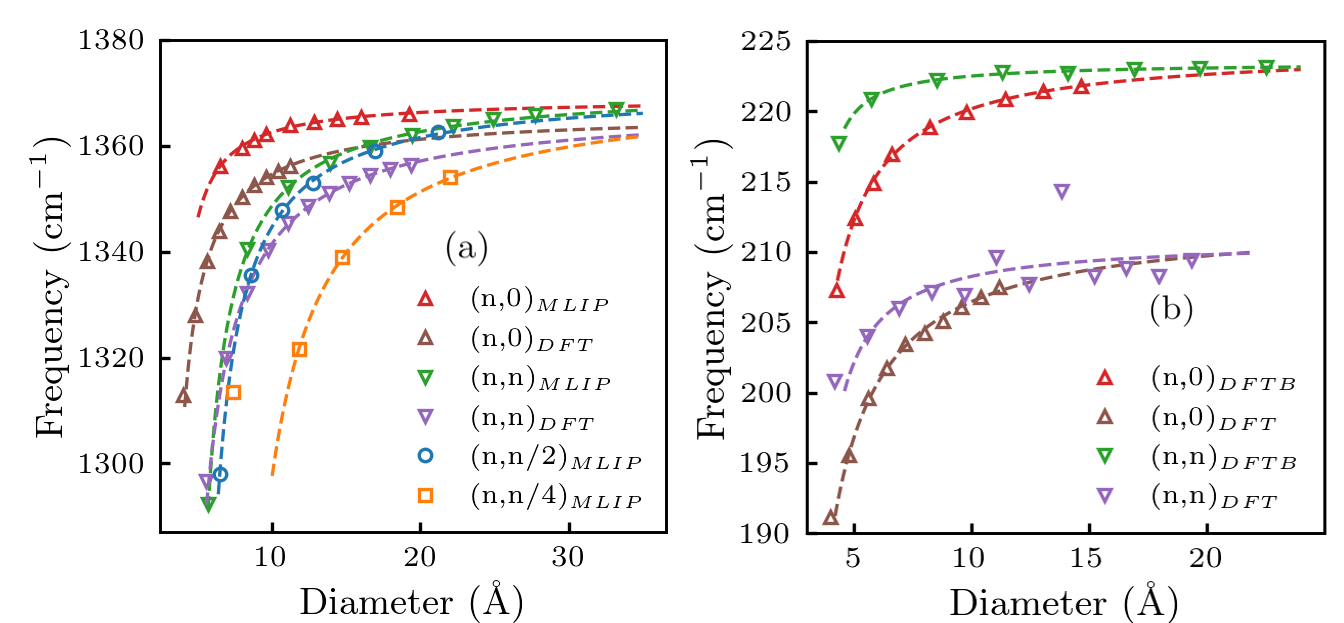}
    \caption{(a) A comparison of high-frequency Raman-active modes as a function of nanotube diameter for different BNNT configurations. (b) The product of the RBM frequency and tube diameter ($\omega_{\mathrm{RBM}} \times d$) as a function of tube diameter for BNNTs calculated with DFTB and DFT.}
    \label{fig:final}
\end{figure}

Figure~\ref{fig:final}(a) summarizes the evolution of the main Raman-active mode for all investigated configurations to allow a full comparison. For small-diameter BNNTs, the frequency of the principal Raman-active mode depends on chirality by tens of $\mathrm{cm^{-1}}$. These chiral-dependent frequency differences decrease with increasing diameter and become less than $5~\mathrm{cm^{-1}}$ for the largest diameters examined in our computations. All spectral branches approach a plateau in the $1363\text{--}1368~\mathrm{cm^{-1}}$ range at larger tube sizes, in good agreement with experimental planar $h$-BN values, regardless of the structural arrangement. This convergence suggests that the vibrational properties of BNNTs tend toward those of planar hexagonal boron nitride ($h$-BN) as curvature effects become less significant.

To investigate whether the RBM frequency is predominantly governed by the nanotube diameter or whether chirality also has a noticeable influence, we show in Fig.~\ref{fig:final}(b) the product of the RBM frequency and the nanotube diameter (expressed in nm). The RBM frequency decreases with increasing diameter, as seen in the previous figures. However, for nanotubes of identical diameter, there are significant variations in the value of the product $\omega_{\mathrm{RBM}} \times d$, which demonstrates that the RBM is not solely determined by the diameter, but that chirality also influences its frequency. The computations were made using the DFT and DFTB methods. Both methods show the same chirality dependence, and the RBM response is ordered consistently for nanotubes of different chiralities. The present agreement shows that the DFTB approach can reproduce the subtle effect of chirality on the RBM frequency with a reliability comparable to that of DFT, despite its lower computational cost.

\begin{figure}
    \centering
 \includegraphics[width=1.05\linewidth]{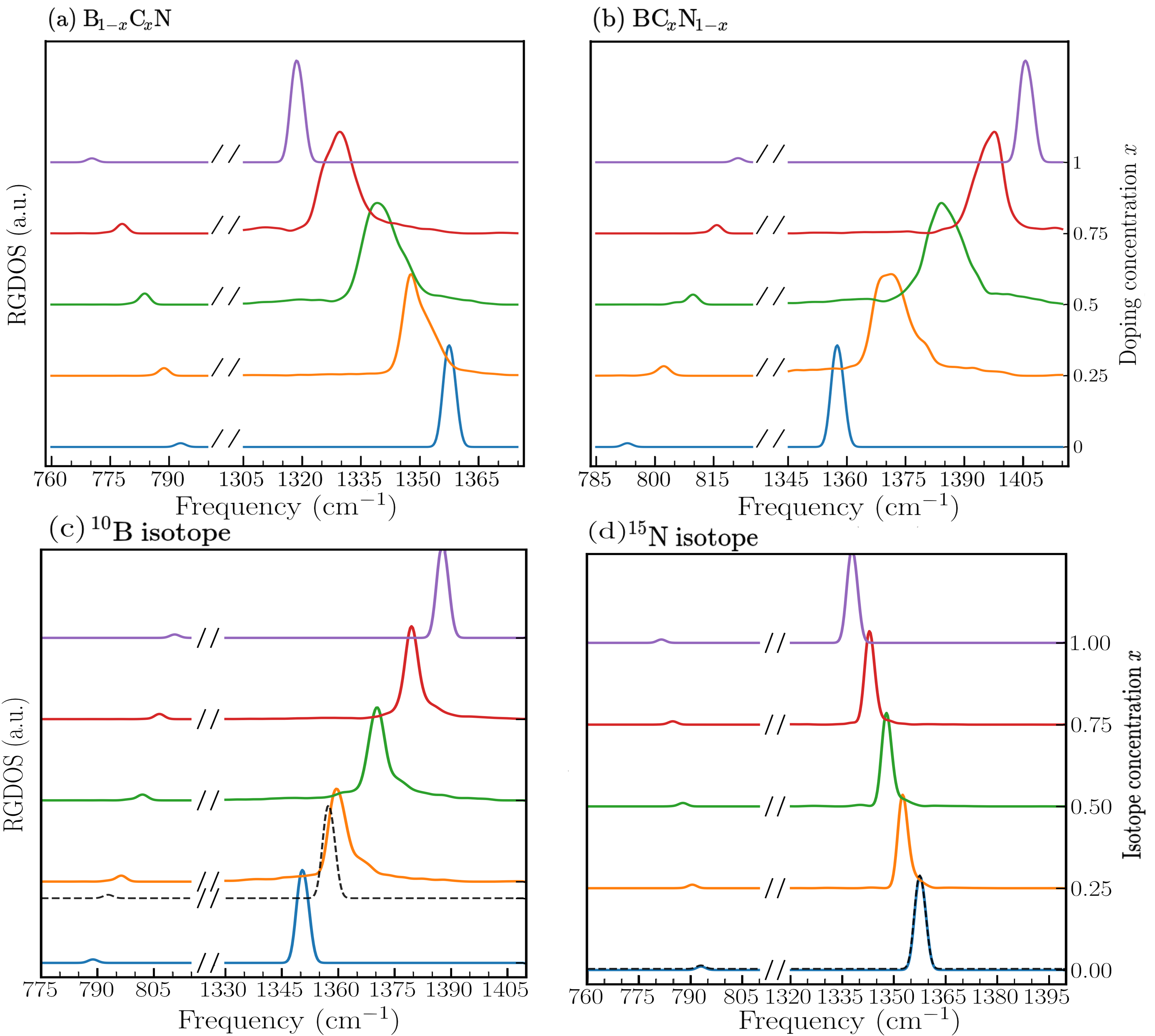}
    \caption{Calculated $\Gamma$-point RGDOS spectra of $(10,10)$ BNNTs as a function of concentration $x$ ($x$ = 0, 0.25, 0.50, 0.75, 1.0) for carbon substitution in (a) $\mathrm{B}_{1-x}\mathrm{C}_x\mathrm{N}$ and (b) $\mathrm{BC}_x\mathrm{N}_{1-x}$, and for isotopic substitution in (c) $^{10}\mathrm{B}_x^{11}\mathrm{B}_{1-x}\mathrm{N}$ and (d) $\mathrm{B}^{15}\mathrm{N}_x^{14}\mathrm{N}_{1-x}$. Dashed lines are pristine reference/natural-abundance states. All spectra are averaged across 20 random configurations with a Gaussian broadening of $3~\mathrm{cm^{-1}}$.}
\label{fig:rgdos_four_Figure}
\end{figure}
In carbon-modified systems the experimental Raman response is controlled by a combination of chemical bond changes and mass perturbations. In concentric $\mathrm{B}_x\mathrm{C}_y\mathrm{N}_z$ heterostructures, the B-N $E_{2g}$ vibration has been reported at $1366~\mathrm{cm^{-1}}$, and a carbon-shell peak at around $1585~\mathrm{cm^{-1}}$~\cite{wu2004raman}. However, the substitutional carbon incorporation leads directly to the characteristic D and G bands of $h$-BCN~\cite{ahmad2014substitutional}. Thus, in particular, ion implantation results in the emergence of a developing G-band at around $1579~\mathrm{cm^{-1}}$ and with an increase in the ion fluence (up to $5 \times 10^{14}~\mathrm{cm^{-2}}$) the D and G features become prominent and stable at around $1370~\mathrm{cm^{-1}}$ and $1585\text{--}1594~\mathrm{cm^{-1}}$, respectively~\cite{ahmad2014substitutional}. These spectral shifts underscore the direct effect of the ion dosage and of the carbon-induced bond contraction on the vibrational properties of BNNTs. However, to deconvolute these complicated bonding effects from the intrinsic effect of the atomic mass disorder, a controlled theoretical framework is needed.

To assess the effect of doping and isotope substitution on the vibrational spectra of $(10,10)$ BNNTs, we calculate the RGDOS~\cite{hashemi2019efficient} [Fig.~\ref{fig:rgdos_four_Figure}] within the mass-approximation method. The spectra for each composition are averaged over 20 independent random configurations with a Gaussian broadening of $3~\mathrm{cm^{-1}}$. This projection scheme is based on the dynamical matrices of the host and the Raman tensors of the pristine system. Thus, the mass approximation provides a useful semi-quantitative baseline for isolating the vibrational effects of mass disorder in carbon-substituted and isotopically modified systems, while keeping the host force constants and structural topology fixed.

The mass approximation framework effectively captures the spectral trends caused by carbon doping [Figs.~\ref{fig:rgdos_four_Figure}(a) and \ref{fig:rgdos_four_Figure}(b)]. For $\mathrm{B}_{1-x}\mathrm{C}_x\mathrm{N}$ ($\mathrm{C}_{\mathrm{B}}$), the substitution of boron with the heavier carbon atom leads to a steady redshift of the optical band from $\sim 1358~\mathrm{cm^{-1}}$ down to $\sim 1318~\mathrm{cm^{-1}}$ with asymmetric broadening of the peak toward higher frequencies. In contrast, the substitution of nitrogen by carbon in $\mathrm{BC}_x\mathrm{N}_{1-x}$ ($\mathrm{C}_{\mathrm{N}}$) results in a large blueshift of around $48~\mathrm{cm^{-1}}$ and broadening of the peak between $x = 0.25$ and $0.75$, due to the lower mass of carbon compared to nitrogen. These results imply that for experimental samples where carbon can reside in either sublattice, the observed Raman profile will be dictated by the competition between $\mathrm{C}_{\mathrm{B}}$-induced redshifts and $\mathrm{C}_{\mathrm{N}}$-induced blueshifts.

Isotopic substitution [Figs.~\ref{fig:rgdos_four_Figure}(c) and \ref{fig:rgdos_four_Figure}(d)] results in a continuous shift without splitting of the spectra throughout the entire composition range from $x = 0$ to $1$, which is typical for one-mode alloy behavior. This is in good agreement with DFT-based results for isotopic bulk $h$-BN \cite{ghafari2025boron}. Due to insufficient mass disturbances, vibrational states cannot be pushed into phononic band gaps, and no discrete localized defect modes appear. Enriched $^{10}\mathrm{B}$ blueshifts the dominant high-frequency optical mode from $\sim 1351~\mathrm{cm^{-1}}$ to $\sim 1388~\mathrm{cm^{-1}}$ (shift of about $37~\mathrm{cm^{-1}}$ from pure $^{11}\mathrm{B}$) [Fig.~\ref{fig:rgdos_four_Figure}(c)]. Conversely, the replacement of $^{14}\mathrm{N}$ with $^{15}\mathrm{N}$ gives rise to a smaller redshift of the order of $20~\mathrm{cm^{-1}}$ [Fig.~\ref{fig:rgdos_four_Figure}(d)]. This difference can be understood in terms of the larger fractional mass change of boron ($\Delta M/M \approx 9.1\%$) compared to nitrogen ($\Delta M/M \approx 7.1\%$) and the larger displacements of the lighter boron sublattice in the high-frequency optical modes as required by center-of-mass conservation.

Different vibrational modes respond differently to isotopic composition. The high-frequency optical modes show large frequency changes, whereas the out-of-plane $A_2$ mode at about $800~\mathrm{cm^{-1}}$ shows a significantly smaller shift. This insensitivity relative to the high-frequency modes mainly stems from the lower frequency of the $A_2$ mode, whose restoring forces are dominated by out-of-plane wall bending and radial deformations with much weaker force constants than those of in-plane covalent bond stretching ($\Delta\omega \propto \omega_0 \Delta M / M$). The dominant high-frequency bands are significantly broadened and asymmetric toward the maximum-disorder isotope composition ($x \approx 0.5$). This behavior is a result of the maximal disorder of the atomic masses, which breaks the translational symmetry of the nanotube lattice and, by inducing a disorder-driven phonon mixing, relaxes the strict $\mathbf{q} \approx 0$ momentum selection rule; thus, it allows the contribution of non-zone-center phonons (from across the Brillouin zone of the unit cell) to the RGDOS spectrum.

\section{Conclusion}
We have carefully studied the Raman-active vibrational modes of the zigzag, armchair, and chiral $(n, n/2)$ and $(n, n/4)$ families of boron nitride nanotubes (BNNTs) utilizing a multi-fidelity computational framework, thereby elucidating their dependence on both nanotube diameter and chiral angle. The results show that the tube diameter is the dominant parameter controlling the vibrational frequencies, while chirality gives rise to significant variations, which are particularly obvious in the regime of small diameters and high curvature.
The chirality-induced frequency splitting is significant for small diameters for the main Raman-active modes associated with high-frequency bond stretching but drops rapidly at first and then decreases gradually with increasing tube diameter, tending asymptotically to the $1363\text{--}1368~\mathrm{cm^{-1}}$ range in the limit of large diameters (approaching the flat $h$-BN monolayer limit). For radial breathing modes (RBMs) we detect a clear inverse dependence on the diameter ($1/d$). Interestingly, when the diameter-normalized frequency ($\omega_{\mathrm{RBM}} \times d$) is analyzed, a distinct chirality-dependent variation is observed at a fixed diameter, which shows that the RBM frequency is not a function of the diameter only, but the chiral geometry must be taken into account.

From a methodological point of view, the integration of Density Functional Theory (DFT), Density Functional Tight-Binding (DFTB), and machine-learning-based interatomic potentials (MLIPs) provides a hierarchical benchmark framework. The close agreement between DFT and the high-throughput DFTB and MLIP approaches, particularly for capturing diameter scaling trends, justifies the usefulness of computationally efficient potentials for structural and vibrational screening of large-scale, complex nanotube architectures.

Finally, in the context of mass-perturbation, we studied site-specific carbon substitution and isotopic engineering via RGDOS. In the computations, we find a sublattice-dependent behavior: a systematic redshift for $\mathrm{C_B}$ and a blueshift for $\mathrm{C_N}$, while isotopic substitution likewise exhibits continuous one-mode alloy behavior. In both cases, no localized defect modes appear in the phononic gaps. Furthermore, $^{10}\mathrm{B}$ enrichment leads to a significantly larger frequency shift compared to $^{15}\mathrm{N}$. This is attributed to the lighter mass and greater vibrational contribution of the boron sublattice. In addition, the out-of-plane bending mode ($A_2$) is extremely insensitive to mass disorder as opposed to the heavily perturbed in-plane bond-stretching modes. These insights provide theoretical guidelines for experimental Raman identification, chirality assignment, and compositional characterization of BNNTs and  shed light on the interplay of curvature, chirality, and chemical/isotopic mass disorder.

\section{Acknowledgments}
We thank Tapio Ala-Nissila for valuable discussion during the project.
We are grateful to CSC–IT Center for Science Ltd. and
Aalto Science-IT project for computational resources. 
I.A.S. acknowledges the Aalto University Science Institute (AScI) for funding his collaborative visit to Aalto University.




\bibliography{main}
\end{document}